# Non-volatile on-chip mid-IR supercontinuum reconfiguration via low-loss phase-change material integration

**Adam Biegański[1,2], Alberto Della Torre[1], Rémi Armand[1], Lamine Ferhat[1], Marko Perestjuk[1,2], Vincent Reboud[3], Jean-Michel Hartmann[3], Nicolas Bresson[3], Chirine Saadi[1], Thach Nguyen[2], Arnan Mitchell[2], Sébastien Cueff[1], Christelle Monat[1] and Christian Grillet[1,*]**

*1: CNRS, ECL, INSA Lyon, UCBL, CPE, INL UMR5270, 69134 Ecully, France*
*2: Integrated Photonics and Application Centre (InPAC), School of Engineering, RMIT University, Melbourne, VIC 3001, Australia*
*3: Université Grenoble Alpes, CEA-LETI, 38054 Grenoble, France*
** christian.grillet@ec-lyon.fr*

*Abstract*: Photonic sensing architectures would greatly benefit from compact, bright, and broadband on-chip light sources, such as a supercontinuum (SC) generated within integrated waveguides. However, an integrated SC source whose properties can be fully and dynamically tailored depending on the intended application has not been obtained yet. The hybrid integration of low-loss phase change materials (PCMs), such as $Sb_2S_3$, onto photonic nonlinear devices enables a post-fabrication dynamic reconfiguration of the waveguide used in the SC process. In this work, we design and manufacture, using CMOS compatible techniques, a hybrid structure yielding non-volatile supercontinuum tuning. Our device consists of an innovative $Sb_2S_3$ layer sandwiched between a SiGe-on-Si waveguide and a high index Ge top cladding. It is designed for nonlinear operation in the mid-IR regime. This architecture allows for a transition between anomalous and normal dispersion regimes upon $Sb_2S_3$ crystallization, while keeping the propagation loss moderate thanks to a minimization of the mode overlap with the PCM. The fabricated hybrid waveguides exhibit experimentally distinct SC spectral properties for different $Sb_2S_3$ states that are consistent with numerical simulations, paving the way towards dynamically tunable supercontinuum integrated light sources.

## 1. Introduction

Supercontinuum (SC) generation phenomenon, whereby a narrowband, high-intensity light pulse undergoes a massive spectral broadening while propagating through a nonlinear medium, constitutes the backbone of numerous photonic systems[1,2]. Since the underlying physics of this process can be dominated by various distinct nonlinear effects, SC sources often exhibit vastly different spectral and temporal characteristics. For instance, when pumped with femtosecond pulses under moderate power, the broadening in the all-normal dispersion regime is primarily controlled by self-phase modulation (SPM) and optical wave breaking (OWB)[3–8], leading to a relatively flat spectrum and highly coherent light. On the other hand, in the anomalous dispersion regime, nonlinear dynamics is primarily governed by the soliton fission and modulation instability[9–11]. Consequently, it yields broader bandwidth at the cost of degraded flatness and coherence. Although dynamic control over the output pulse characteristic could enable the development of versatile devices, most existing architectures underpinning SC generation do not allow post-fabrication modifications. This limitation is particularly cumbersome for mid-infrared (mid-IR) spectroscopy systems - powerful tools for the detection of a multitude of gaseous and liquid molecules that commonly operate in the 2-13 µm wavelength range[12–15]. Depending on the chosen spectroscopy technique, high bandwidth (e.g. direct absorption spectroscopy[16,17]) or high coherence (e.g. dual comb spectroscopy[18]) of the source can be favored. Moreover, spectral fingerprints of different molecules are often widely separated. Demonstrated to date mid-IR SC sources are, in most cases, pumped using table-top parametric lasers offering high operational wavelength flexibility. However, the ongoing pursuit towards miniaturization aims at their imminent replacement with integrated semiconductor lasers which have severely constrained tuning potential. In this context, adjusting the SC spectral span and features while keeping the characteristics of the pump light source constant appears highly desirable.

Reconfigurable on-chip SC sources were previously demonstrated through the modification of the input pulse temporal shape[19] or polarization[20,21]. While these approaches enable accurate tailoring of the output pulse spectrum, they inherently require highly complex architectures, typically involving cascaded interferometers and phase modulators, as well as an external optical amplifier. Although conceptually simpler, experimental demonstrations of dynamically tunable waveguide dispersion profiles remain scarce and have so far relied mainly on volatile thermo-optic effects[22]. Integrated devices based on this mechanism will however suffer from excessive power consumption and large footprint.

Alternatively, a route to reversible dispersion switching can be offered by employing phase-change materials (PCMs). These materials exhibit two different structural states: amorphous and crystalline, with different optical properties. They can be reversibly switched from one state to the other using integrated microheater[23,24] or laser pulses[25–27]. Integrations of emerging low-loss PCMs such as $Ge_2Sb_2Te_3S_2$ (GSTS)[28], $Sb_2Se_3$[29] or $Sb_2S_3$[30] on photonic devices operating in the mid-IR regime were recently reported. Nonetheless, an easy integration of PCMs as a top cladding onto nonlinear waveguides (similar to the geometry of ref.[31]) is not viable because of two problems. First, even low-loss PCMs can induce strong light attenuation caused by scattering on crystal grains when the overlap with guided modes is large[32], as needed for such a simple waveguide geometry to induce a significant dispersion profile shift. Secondly, waveguides operating in the mid-IR regime exhibit much higher dimensions than their near-IR counterparts. As we previously demonstrated, a 100 nm thick $Sb_2S_3$ top cladding deposited onto a standard micrometer thick mid-IR SiGe-on-Si waveguide results in a poor light interaction with the PCM, which is below 1%[30]. Consequently, non-negligible dispersion modification with such a simple hybrid waveguide structure would require a micrometer-scale PCM thickness, effectively making them difficult to re-amorphize after crystallization, a major roadblock to eventually achieve reversible tuning operation.

Here, we present a novel hybrid geometry in which a thin $Sb_2S_3$ layer is sandwiched between the waveguide core and a high index top cladding. This architecture boosts tunability while keeping the propagation loss moderate thanks to the low optical overlap with the PCM. The concept is implemented on the SiGe-on-Si photonic platform, which has previously been used for high performance mid-IR SC generation[33–35]. As a PCM, we chose $Sb_2S_3$[36] due to its high transparency in the mid-IR regime[30] and good refractive index matching to SiGe in the crystalline state. Via numerical simulations, we showcase its potential and elucidate the impact of the PCM phase transition on the SC generation dynamics. Next, we fabricate the waveguide using CMOS-compatible techniques and generate SC pumped at 3.7 μm with very distinct spectral signatures in the amorphous and crystalline $Sb_2S_3$ states, respectively. To the best of our knowledge, the reported work is the first demonstration of non-volatile SC tuning on an integrated platform via waveguide properties modification across any wavelength regime, and the first to tune a nonlinear optical phenomenon using a phase-change material. This hybrid structure geometry thus provides an elegant and attractive route towards the realization of fully and dynamically reconfigurable SC integrated sources.

## 2. Conceptual explanation and principle of operation of the switchable supercontinuum generation

The proposed waveguide geometry aims to maximize the guided mode profile changes induced by the $Sb_2S_3$ phase transition, while simultaneously maintaining a minimal optical field overlap with the crystalline PCM layer, so as to mitigate propagation loss. The conceptual design is illustrated in Figure 1. It is based on a SiGe-on-Si waveguide, where an $Sb_2S_3$ layer is sandwiched between the SiGe core and the Ge top cladding along the entire waveguide length. Due to their larger interaction with top cladding layers, only transverse-electric (TE) polarized guided modes are considered. By switching the $Sb_2S_3$ phase, it is possible to substantially modify the mode profile. $Sb_2S_3$ in the amorphous phase, due to its drastically lower refractive index (∼2.68 at the wavelength of 3.7 μm) than the waveguide (∼3.58) and the top cladding (∼3.99), effectively shields the guided mode from the Ge top layer. Consequently, the mode remains mostly confined within the SiGe core underneath. In contrast, in the crystalline state, the $Sb_2S_3$ refractive index (∼3.57) is closely matched to that of SiGe, which now allows the mode to overlap with the top Ge waveguide layer and to significantly interact with it. This disparity is particularly pronounced at short wavelengths, whereas the two mode profiles tend to become alike as the wavelength increases and approaches the waveguide cut-off. Different spatial distributions of those modes result in variations in their related nonlinear parameters and dispersion profiles, the two primary factors governing nonlinear pulse propagation and spectral broadening upon supercontinuum generation. As a result, this architecture yields very distinct output SC spectral signatures for different $Sb_2S_3$ phases, between which the device can be reversibly switched. Compared to the standard design using $Sb_2S_3$ as a waveguide top cladding[30], our approach enables a remarkable tunability enhancement. Meanwhile, the moderate mode overlap with the PCM layer allows for the additional propagation loss in the crystallized layer to be kept at an innocuously low level.

Despite similarities with the slot-waveguide architecture in the amorphous $Sb_2S_3$ phase, the current structure does not support slot modes due to the large thickness of the waveguide, which energetically favours the mode to be confined within the SiGe or Ge films.

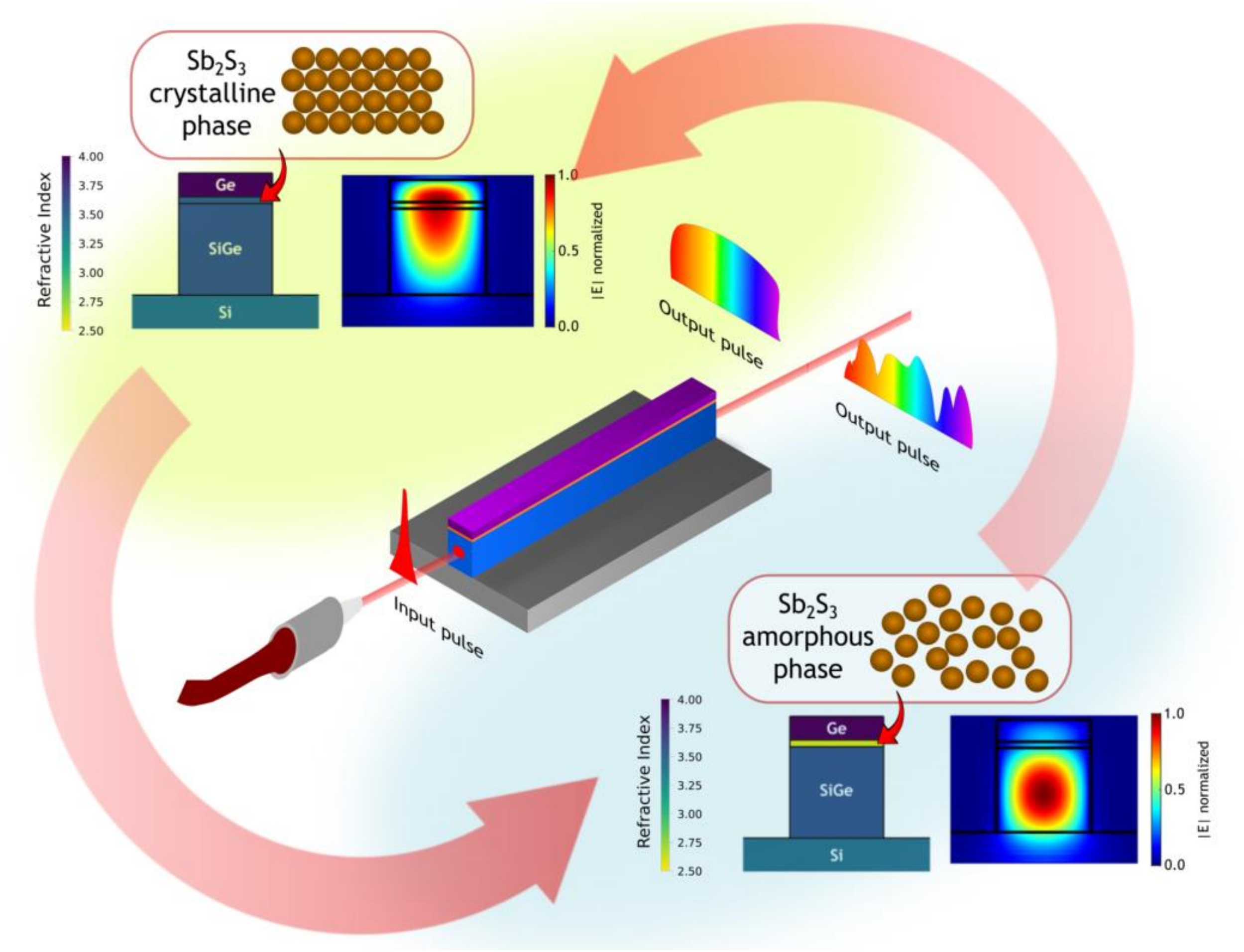

**Figure 1.** Principle of the tunable supercontinuum generation in a hybrid PCM-based waveguide. An input pump pulse of short duration (~100-200 fs) and high peak power (~1 kW) is injected into the waveguide. Depending on the $Sb_2S_3$ state that is inserted between the SiGe and Ge layers, the propagating mode is either confined mostly in the SiGe core (amorphous phase) or strongly interacts with the Ge top layer as well (crystalline phase). Variation in TE polarized mode profiles results in distinct nonlinear parameter and dispersion profiles, which consequently lead to different spectral shapes of the generated supercontinuum (output pulse). $Sb_2S_3$ phase transition can be reversibly controlled by the user.

## 3. Waveguide design

The architecture of the designed waveguide, intended to operate at a 3.7 μm wavelength, is presented in Figure 2a. It comprises a 50 nm thick $Sb_2S_3$ and a 280 nm thick Ge layers consecutively deposited atop a 3.0 μm wide and 3.3 μm thick $Si_{0.6}Ge_{0.4}$-on-Si waveguide along its entire length of 9 mm. 6 nm thick MgO intermediate films beneath and above the $Sb_2S_3$ are inserted in the stack to improve adhesion between $Sb_2S_3$ and SiGe or Ge layers. The structure is encapsulated with a 5 nm thick $Al_2O_3$ layer in order to passivate the Ge film and reduce propagation loss.[37]

The optical properties of the designed waveguide were simulated using the finite difference eigenmode solver of Ansys Lumerical Mode. Mode profiles of the fundamental TE mode in the amorphous and crystalline $Sb_2S_3$ phases at the wavelength of 3.7 µm are shown in Figure 2b and Figure 2c, respectively. The refractive indices of the $Sb_2S_3$ and Ge films, used for the simulations, are provided in the Supplementary Materials.

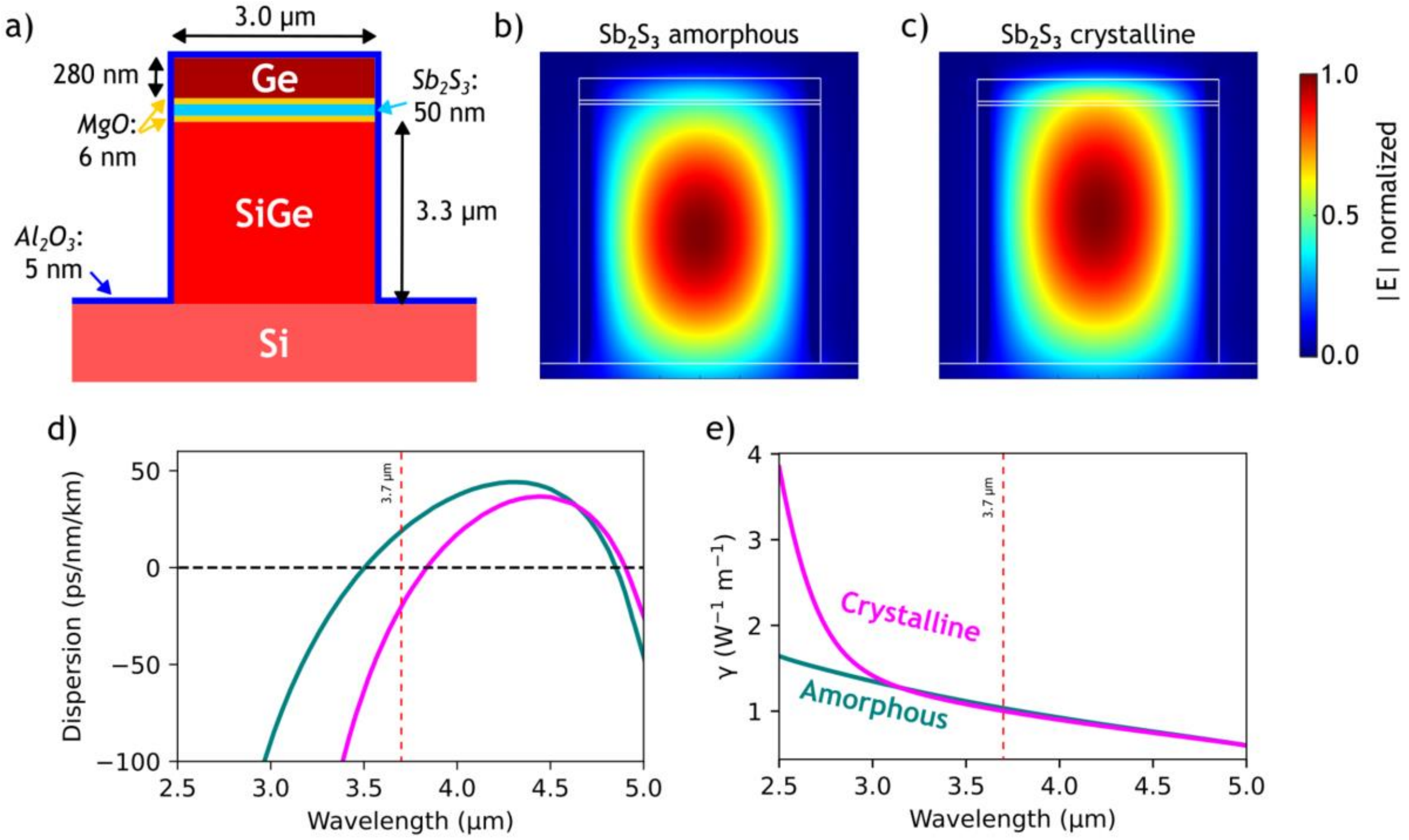

**Figure 2. a)** Geometry of the fabricated waveguide along with the calculated electric field intensity of the fundamental TE mode at the wavelength of 3.7 µm for the **b)** amorphous and **c)** crystalline $Sb_2S_3$ state. **d)** dispersion profiles and **e)** mode nonlinear parameter $\gamma$ in the mid-IR regime in the amorphous (teal green) and crystalline (magenta) $Sb_2S_3$ phases.

Figure 2d and Figure 2e show the dispersion profile and nonlinear parameter $\gamma$ associated with the fundamental mode of the waveguide as functions of wavelength, for amorphous and crystalline $Sb_2S_3$ layers. The nonlinear parameter $\gamma$ is calculated as:

$$\gamma = \frac{n_{2\,eff}\,\omega}{c\,A_{eff}} \tag{1}$$

where $\omega$ is the light angular frequency, $n_{2\,eff}$ is the waveguide effective Kerr coefficient, c is the speed of light in vacuum and $A_{eff}$ is the mode effective area. The effective Kerr coefficient is estimated as a weighted average of the material Kerr coefficients of Ge ($7.5 \times 10^{-18}$ $m^2/W$)[38] and $Si_{0.6}Ge_{0.4}$ ($4.0 \times 10^{-18}$ $m^2/W$)[17], where the weights correspond to the mode overlap with each layer at each wavelength. Due to its minimal overlap (< 1%), the $Sb_2S_3$ nonlinear contribution is considered to be negligible.

In the amorphous $Sb_2S_3$ phase, the waveguide is single mode beyond a 3.80 µm wavelength and has a cut-off at 5.28 µm. Upon $Sb_2S_3$ crystallization, these values increase to 3.95 µm and 5.33 µm, respectively (not shown here). In both states, it exhibits a shallow anomalous dispersion regime with a maximum dispersion value of around 44 ps/nm/km and 36 ps/nm/km in the amorphous and crystalline state, respectively (Figure 2d). Nonetheless, the two zero-dispersion wavelengths (ZDWs) are strongly shifted from 3.50 µm and 4.85 µm to 3.83 µm and 4.90 µm upon the phase transition, which toggles the dispersion regime at the wavelength of interest of 3.7 µm from anomalous to normal. The mode nonlinear parameter $\gamma$ (Figure 2e) is higher in the crystalline phase below a 3.0 µm wavelength due to lower mode effective area and higher overlap with the highly nonlinear

Ge top cladding in this regime. Beyond this wavelength, it remains relatively unchanged between the two states. All the mode parameters are summarized in Table 1.

| $Sb_2S_3$ phase | D (ps/nm/km) | $A_{eff}$ ($\mu m^2$) | $n_{2\,eff}$ ($m^2/W$) | $\Gamma_{Ge}$ (%) | $\Gamma_{PCM}$ (%) | $\gamma$ ($m^{-1}W^{-1}$) |
| --- | --- | --- | --- | --- | --- | --- |
| amorphous | 19 | 6.63 | $4.05 \cdot 10^{-18}$ | 1.29 | 0.37 | 1.01 |
| crystalline | -20 | 6.94 | $4.10 \cdot 10^{-18}$ | 2.91 | 0.84 | 1.04 |

**Table 1.** Dispersion (D), mode effective area ($A_{eff}$), effective Kerr coefficient ($n_{2\,eff}$), nonlinear parameter ($\gamma$), mode overlap with Ge layer ($\Gamma_{Ge}$) and mode overlap with $Sb_2S_3$ layer ($\Gamma_{PCM}$) for both $Sb_2S_3$ states at the pump wavelength of 3.7 μm for the TE polarized fundamental mode.

## 4. Experimental results

The device was fabricated by electron-beam evaporation of top cladding materials onto a SiGe-on-Si photonic waveguide. The waveguide adjacent area remained unclad due to a simple and lithography-free self-aligned lift-off technique. The structure was then capped with an $Al_2O_3$ film using atomic layer deposition (ALD). Full details of the fabrication flow can be found in the Methods section. A Scanning Electron Microscope (SEM) image of the cladded waveguide is presented in Figure 3.

We performed $Sb_2S_3$ crystallization by heating the sample on a hot plate up to the temperature of 270°C with a ramp of 10°C/min and total time of 3h. We carried out measurements of the waveguide’s linear propagation loss, nonlinear transmission and SC generation before and after the thermally induced phase transition.

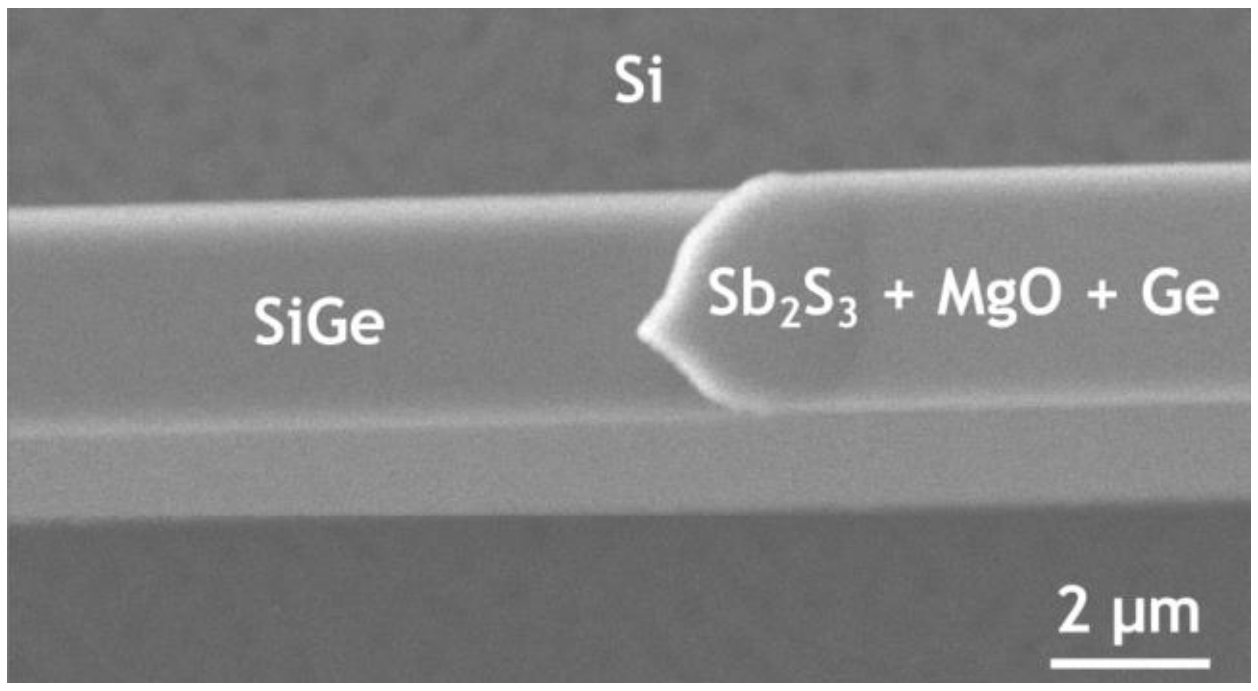

**Figure 3.** SEM picture of the fabricated waveguide. Unintentional, sub-millimeter long, delamination of the top cladding materials is visible on the right side of the image, close to the chip edge.

### *4.1 Propagation loss measurements*

First, we studied the waveguide linear propagation loss by analysing the Fabry–Perot fringes caused by the end-facet chip reflection in the TE-polarized transmission spectrum, using a continuous-wave optical parametric oscillator (OPO, Excelitas Technologies Corp.) operating at a wavelength of 4.086 μm, under a low input power of 1 mW. A schematic of the full experimental setup, along with measurements details, can be found in the Supplementary Materials.

Based on the contrast between the minimum maximum transmission values in the oscillations (Figure S3), we inferred the propagation loss in the amorphous phase to be 4.1 ± 0.5 dB/cm, where the error was mostly related to waveguide length measurement uncertainties. This was approximately one order of magnitude greater than our previous studies on similar unclad SiGe-on-Si devices, reported to be below 0.5 dB/cm around the wavelength of 4 μm[39,40]. This extra loss was likely due to impurities in the evaporated additional Ge top layer that were only partially passivated during the $Al_2O_3$ deposition. The propagation loss increased up to 6.3 ± 0.7 dB/cm after $Sb_2S_3$ crystallization. This rise was attributed to the enhanced mode interaction with the Ge layer, as well as due to the scattering on crystallized $Sb_2S_3$ grain boundaries[30,32].

### *4.2 Nonlinear transmission*

We then characterized the waveguide nonlinear transmission behaviour for TE polarization. For all nonlinear experiments we used a pulsed optical parametric amplifier (OPA, MIROPA-fs, Hotlight Systems) operating at a wavelength of 3.7 μm with a repetition rate of 63 MHz and ~200 fs pulse duration. Light was edge-coupled in and out of waveguides with the help of two mid-IR lenses (0.2 numerical aperture), with a coupling loss of approximately 5 dB per facet. The output signal was detected by a HgCdTe photodetector (VIGO Photonics, LabM-I-5).

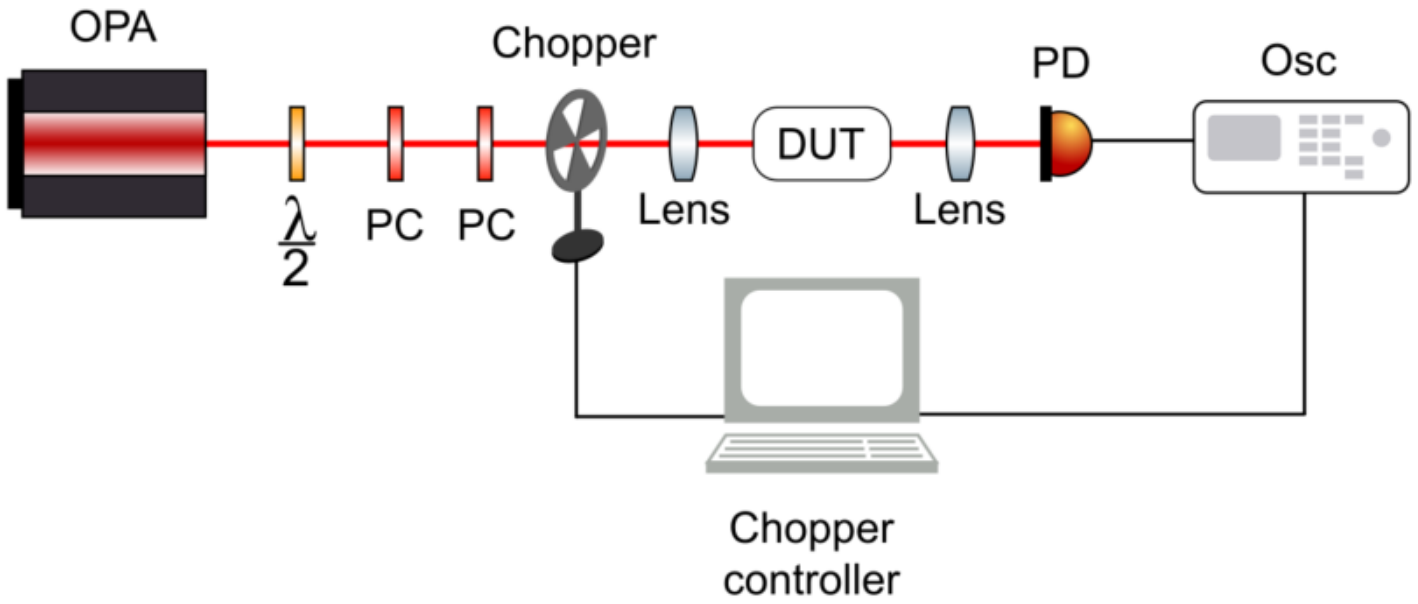

**Figure 4.** Experimental setup used for nonlinear transmission measurements. DUT: device under test, PD: photodetector, Osc: oscilloscope, PC: polarization controller, λ/2: half-waveplate.

During the experiment, the laser power was gradually increased using the set of polarizers until reaching an average input power of 90 mW, which corresponded to a pulse peak power of around 6 kW. Accounting for a coupling loss of 5 dB per facet, the maximal peak power coupled into the waveguide was 2.25 kW. The experimental setup is presented in Figure 4. In order not to saturate the photodetector, we placed a 20 dB neutral density filter in front of it. Results are shown in Figure 5 for both amorphous and crystalline phases of the PCM. Aside from a vertical offset, the two transmission curves exhibit nearly identical power dependent evolution before and after $Sb_2S_3$ crystallization, with a minor roll-off above 1 kW coupled peak power (40 mW average power). This confirms that the $Sb_2S_3$ phase has a negligible impact on the nonlinear loss dynamics, and does not induce, for instance, any additional nonlinear loss.

Yet, the 10 dB difference in transmitted power, recorded even in the low-power regime, is larger than what might be expected from the sole loss increase in the crystalline PCM previously measured at 4.086 um wavelength. This might suggest either an underestimation of the propagation loss after the $Sb_2S_3$ crystallization by the Fabry-Perot technique, a change of the in/output coupling efficiency upon PCM phase transition or some distinct loss mechanism upon pulse excitation (involving spectral broadening for instance) with respect to CW light measurement, possibly caused by multiple scattering events randomly occurring along the waveguide length when the PCM is in the crystalline phase. Importantly, the similar roll-off trend observed above 0.5 kW coupled peak power for both states highlights that this does not seem to impact the overall nonlinear strength of the waveguide. This is further validated by the SC generation measurements performed on the hybrid waveguides in the next section.

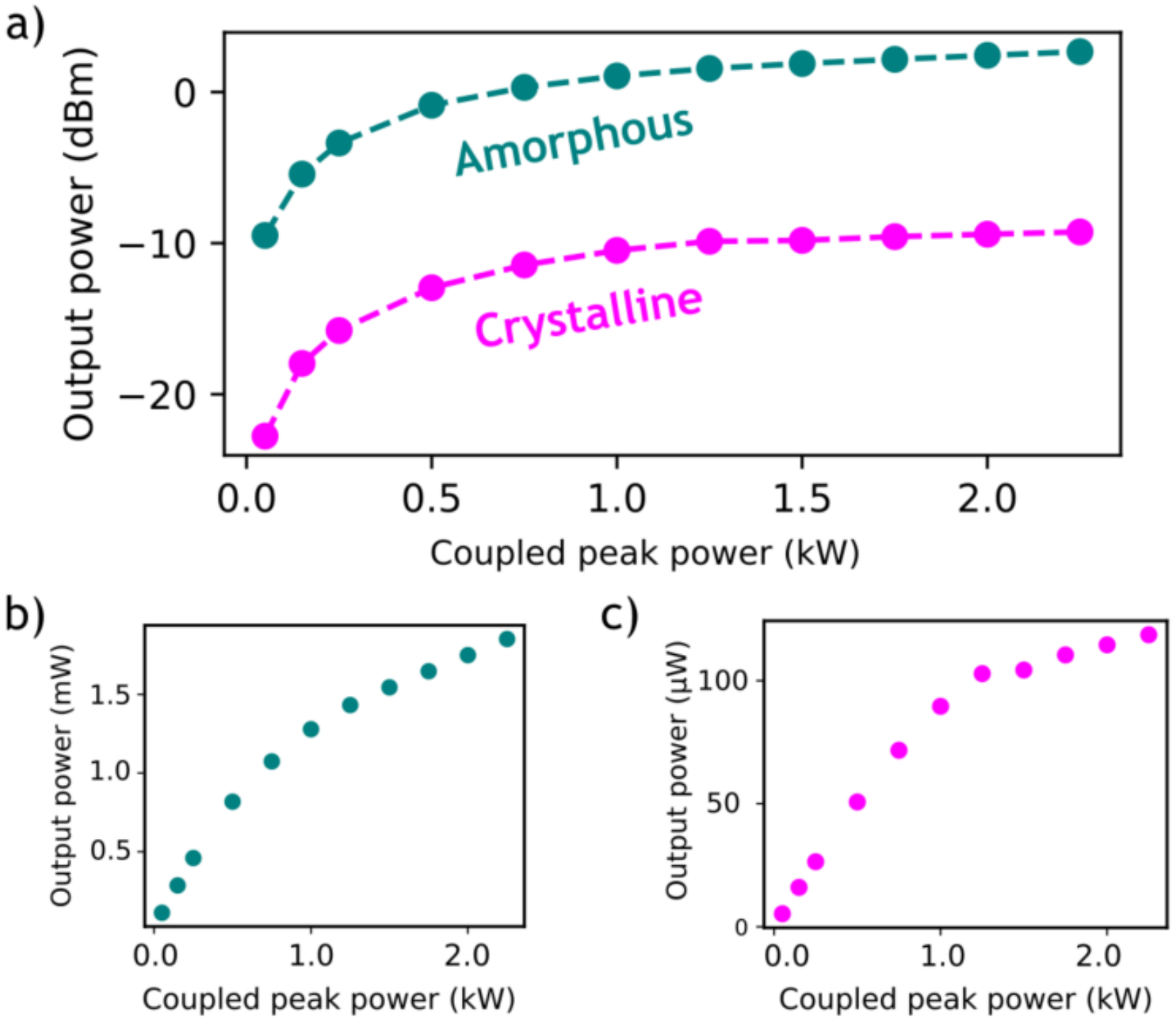

**Figure 5. a)** Comparison of the transmitted power across the hybrid PCM/SiGe waveguide in the amorphous (teal green) and crystalline (magenta) $Sb_2S_3$ phase as a function of coupled peak power on a semi-logarithmic scale. Transmitted power (linear scale) in **b)** the amorphous phase and **c)** the crystalline phase.

### *4.3 Supercontinuum generation*

During the SC generation experiment, spectra were collected using an FTIR analyser (Thorlabs, OSA205C). Results illustrating the spectral broadening up to the coupled peak power of 3.0 kW are presented in Figure 6.

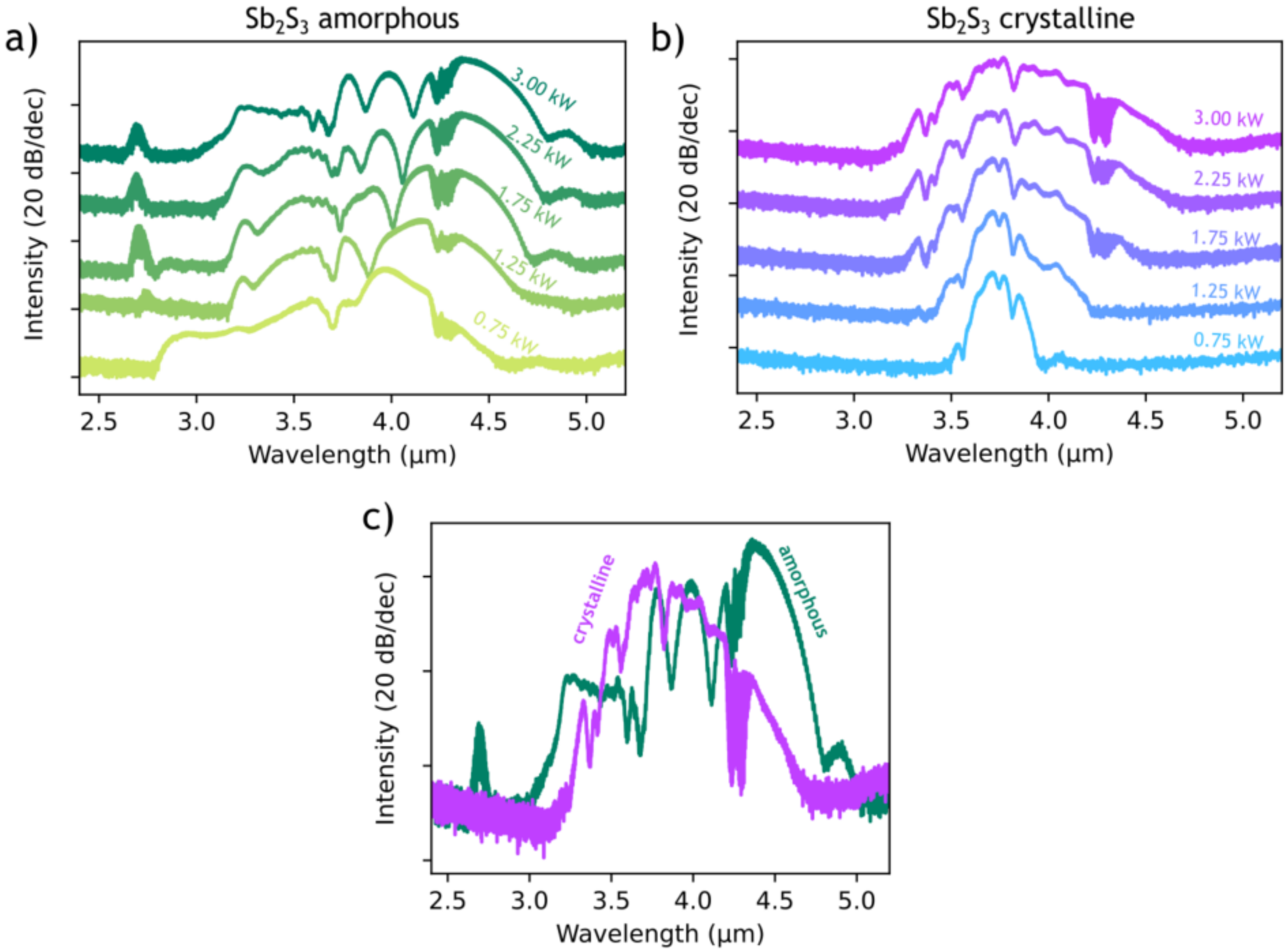

**Figure 6.** Supercontinuum generation in the **a)** amorphous and **b)** crystalline $Sb_2S_3$ phase. The average input pump power is gradually increased from 30 mW to 120 mW, corresponding to variations of the coupled peak power between 0.75 kW and 3.0 kW, as indicated on the graphs. **c)** Superimposed spectra for the maximum 3 kW coupled peak power in both PCM states.

As expected in the anomalous dispersion regime, the SC spectrum in the amorphous $Sb_2S_3$ phase (Figure 6a) exhibits a highly irregular shape, characteristic of nonlinear broadening driven by soliton fission. At the coupled peak power of 3 kW, the -20 dB bandwidth spans from 3.18 μm to 4.75 μm. It features a distinct dispersive wave (DW) at 2.70 μm that emerges at relatively low powers and which is close to the phase matching condition (~2.83 μm) with the input pulse, inferred from the waveguide dispersion profile. Beyond 1.25 kW coupled peak power, spectra display only slight shape differences and marginally broader bandwidths with increasing input power.

In contrast, the spectra obtained in the crystalline phase (Figure 6b) display an overall improved spectral flatness and a slightly narrower -20 dB bandwidth from 3.28 μm to 4.59 μm at maximum power. This signature is more consistent with SC mainly driven by SPM, which is typical for pumping in the normal dispersion regime. Across all recorded spectra, distinct dips (other than the $CO_2$ absorption peak around the wavelength of 4.2 μm) are observed at specific wavelengths. Since these dips do not scale with power, they do not originate from nonlinear dynamics. Instead, they are likely the result of scattering at crystalline grains mentioned in the previous section. The change in the spectral evolution in each $Sb_2S_3$ state ultimately yields clearly distinct output characteristics (Figure 6c at maximum power).

## 5. Numerical modelling

To confirm the distinct SC generation dynamics and clarify the role of the $Sb_2S_3$ state, we simulated pulse propagation through the nonlinear hybrid waveguides by solving the generalized nonlinear Schrödinger equation (GNLSE) via the Split-Step Fourier Method (SSFM) algorithm. The propagation loss considered in the simulation was estimated from Fabry-Perot measurement at 4.086 μm and extrapolated, at a 3.7 μm wavelength to be 4 dB/cm in the amorphous and 8 dB/cm in the crystalline $Sb_2S_3$ phase. A detailed description of this extrapolation, together with an overview of all the parameters used in the simulation can be found in the Supplementary Materials.

In simulations, we did not consider any extra scattering loss in the $Sb_2S_3$ crystalline phase, which appeared in the *Nonlinear transmission* section, since its underlying origin was not yet fully established. Furthermore, we thought that this extra loss was not uniformly distributed along the waveguide but occurred at discrete crystal grain boundaries randomly distributed throughout the entire length. Since the onset of the transmission roll-off appeared at similar input powers for both $Sb_2S_3$ phases on Figure 5, we assumed, accordingly, that these additional scattering centers did not impact much the overall nonlinear spectral dynamics.

### *5.1 Spectral broadening*

For each of the $Sb_2S_3$ phase we simulated the output spectral shape for increasing coupled peak power, as well as the broadening evolution along the waveguide for the maximum coupled peak power (3 kW). Simulation results are presented in Figure 7.

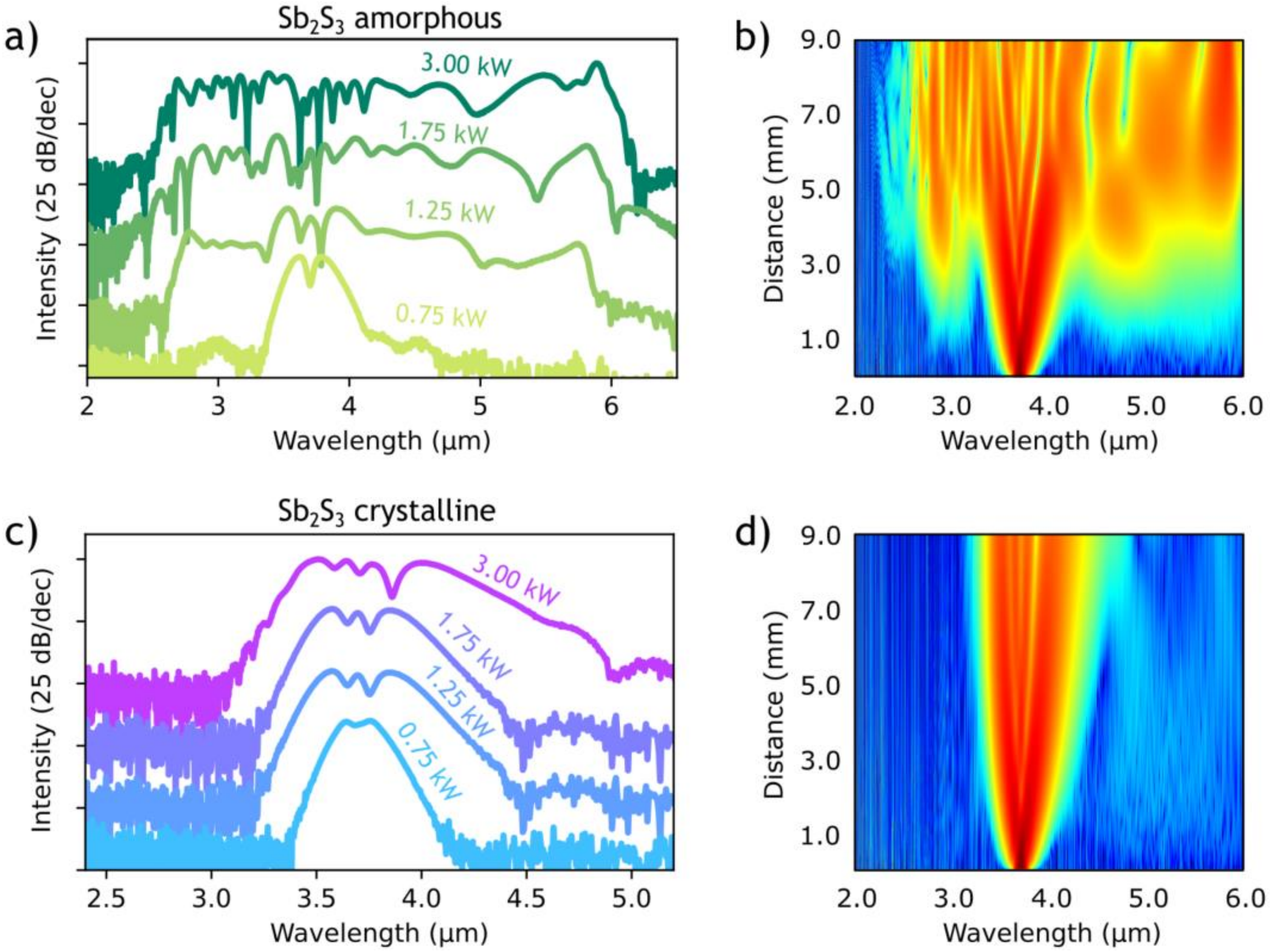

**Figure 7.** Results of the SSFM simulation. **a)** Output spectral shape for the amorphous $Sb_2S_3$ phase, for increasing coupled peak power indicated on the curves, **b)** Spectral broadening evolution along the waveguide length at 3.0 kW coupled peak power for the amorphous $Sb_2S_3$ phase. **c)** Output spectral shape for the crystalline $Sb_2S_3$ phase, for increasing coupled peak power indicated on the curves, **d)** Spectral broadening evolution along the waveguide length at 3.0 kW coupled peak power for the crystalline $Sb_2S_3$ phase.

As shown in Figure 7b, the spectral broadening in the amorphous $Sb_2S_3$ state stems from soliton fission occurring at a waveguide length of approximately 3 mm. Despite similar spectral features at the initial development stage, the simulated spectra (Figure 7a) significantly exceed the experimental results in terms of wavelength span, as a -20 dB bandwidth spreading from 2.55 μm to 6.06 μm is numerically reached at the maximum power. On the other hand, the spectral broadening in the crystalline $Sb_2S_3$ state (Figure 7c) shows a good agreement with experimental results for all analysed coupled peak power in terms of spectral shape and bandwidth. As expected in the normal dispersion regime, it is only driven by SPM. It can be noticed in Figure 7d, that due to the high propagation loss and short waveguide length, it does not reach its final shape. Further increasing the input power or waveguide length would lead to even broader output spectrum.

### *5.2 First-order coherence*

Given the similarities between experimental and simulated results in both cases, we believe that our model properly reflects dynamics at play. To provide a deeper insight into the differences between SC spectra upon the $Sb_2S_3$ phase transition, we calculated the first-order coherence $g^{(1)}$ at the coupled peak power of 3 kW as[41]:

$$g_{12}^{(1)}(\lambda) = \left|\frac{\langle E_1^*(\lambda)\, E_2^*(\lambda)\rangle}{\sqrt{\langle |E_1(\lambda)|^2\rangle \langle |E_2(\lambda)|^2\rangle}}\right| \tag{2}$$

where the angle brackets denoted an ensemble average over ten independently generated pairs of supercontinua $E_{1,2}(\lambda)$ with random input noise. Noise was modelled by adding one photon per mode, similarly as in Ref. [41]. Results are presented in Figure 8 for the amorphous (a) and crystalline (b) $Sb_2S_3$ phase.

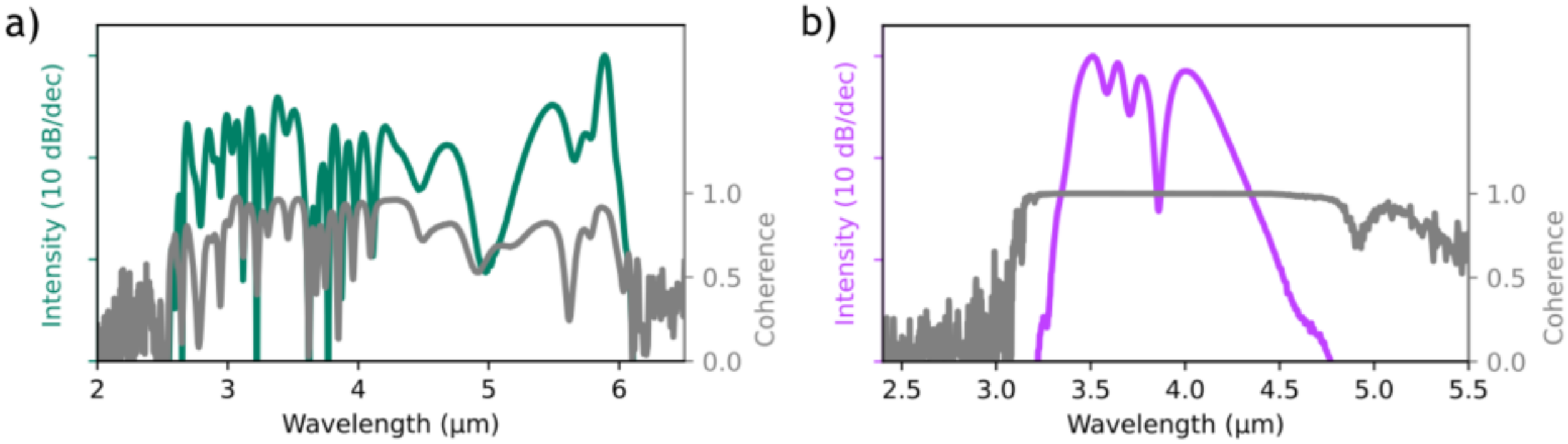

**Figure 8.** Output spectral shape numerically obtained at the output of 9 mm long hybrid waveguides together with coherence simulation for the coupled peak power of 3.0 kW and the **a)** amorphous and **b)** crystalline $Sb_2S_3$ state.

The spectrum in the amorphous phase exhibits significant coherence deterioration in the entire wavelength span, likely due to the noise seeding modulation instability process. In contrast, coherence in the crystalline phase is fully preserved, as expected for a normal dispersion regime.

## **6. Discussion**

Both experimental and numerical results demonstrate that significant differences in the SC spectral bandwidth and flatness are obtained upon $Sb_2S_3$ crystallization, originating from the distinct nonlinear dynamics driving the SC generation phenomenon. Incorporating first-degree coherence into the simulations further highlights this contrast. These intrinsic differences re-emphasize the advantage of being able to switch between the two SC generation regimes, depending on whether bandwidth or coherence is more critical for the intended application. Nonlinear dynamics in the anomalous dispersion regime (contrary to the normal regime) is exceptionally sensitive to even minor dispersion variations. For that reason, discrepancies between numerical simulations and experimental results in the amorphous $Sb_2S_3$ state (manifested as a slight misalignment of the DW position and high-power spectral broadening) likely stem from minor inaccuracies in modeling the complex multi-stack architecture of the fabricated waveguide.

We would like to emphasize that the present work represents only a proof-of-concept demonstration and leaves several avenues for optimization. In particular, the contrast between the spectra generated in the amorphous and crystalline $Sb_2S_3$ phases can be strongly enhanced through a reduction of the propagation loss. The primary limitation of the current architecture originates from the absorption at the impurities in the Ge layer. Employing an alternative top cladding material, combining high refractive index ($n > n_{SiGe}$) and transparency in the mid-IR regime could further increase tunability capabilities.

Besides switching the dominant nonlinear mechanism responsible for spectral broadening thanks to a change in the dispersion sign at the pump wavelength, the presented approach enables the tuning of various spectral features of the SC, such as the wavelength coverage. Other related examples are provided in the Supplementary Materials, where slightly different hybrid PCM SiGe waveguide geometries have also been used and exhibit distinct SC characteristics upon PCM phase transition. This proves that PCM represents a viable technique to vary the SC characteristics, as driven by small or large waveguide dispersion changes.

Although the reverse $Sb_2S_3$ phase transition is not demonstrated here, this does not represent a fundamental constraint of the proposed architecture. Given the small thickness (50 nm) of $Sb_2S_3$, the material could be re-amorphized using an integrated microheater, as already demonstrated elsewhere in Sb-based PCMs[23,42,43]. This will be the objective of our future work. Ultimately, such reconfigurable device could serve as the core element of next-generation sensing platforms, enabling simultaneous, high-sensitivity detection of multiple molecular species.

## 7. Conclusion

We have demonstrated that, thanks to a waveguide geometry where a thin $Sb_2S_3$ PCM was sandwiched between a SiGe waveguide and a high index Ge top cladding, we could strongly modify waveguide dispersion profile upon $Sb_2S_3$ phase transition, consequently enabling a switch between soliton fission driven and SPM driven SC generation, with output spectra exhibiting significantly different shape and coherence properties. At the core of our design concept, the PCM material was leveraged so as to profoundly change the guided mode properties between the different phases, while limiting the mode overlap with the $Sb_2S_3$ material in order to mitigate the loss it might otherwise induce. This elegant and new design thus overcame the limiting trade-off of prior hybrid waveguide geometries that attempted to exploit PCM for creating reconfigurable devices. To the best of our knowledge this is the first demonstration of non-volatile SC tuning in integrated photonic platforms and the first tuning of a non-linear optical phenomenon that employs a phase-change material. The contrast between the spectra could be further enhanced by using a longer waveguide or higher input power, while the demonstrated geometry is compatible with the ability to relatively easily induce reversible changes of hybrid waveguide architectures for fully reconfigurable supercontinuum applications.

## 8. Methods

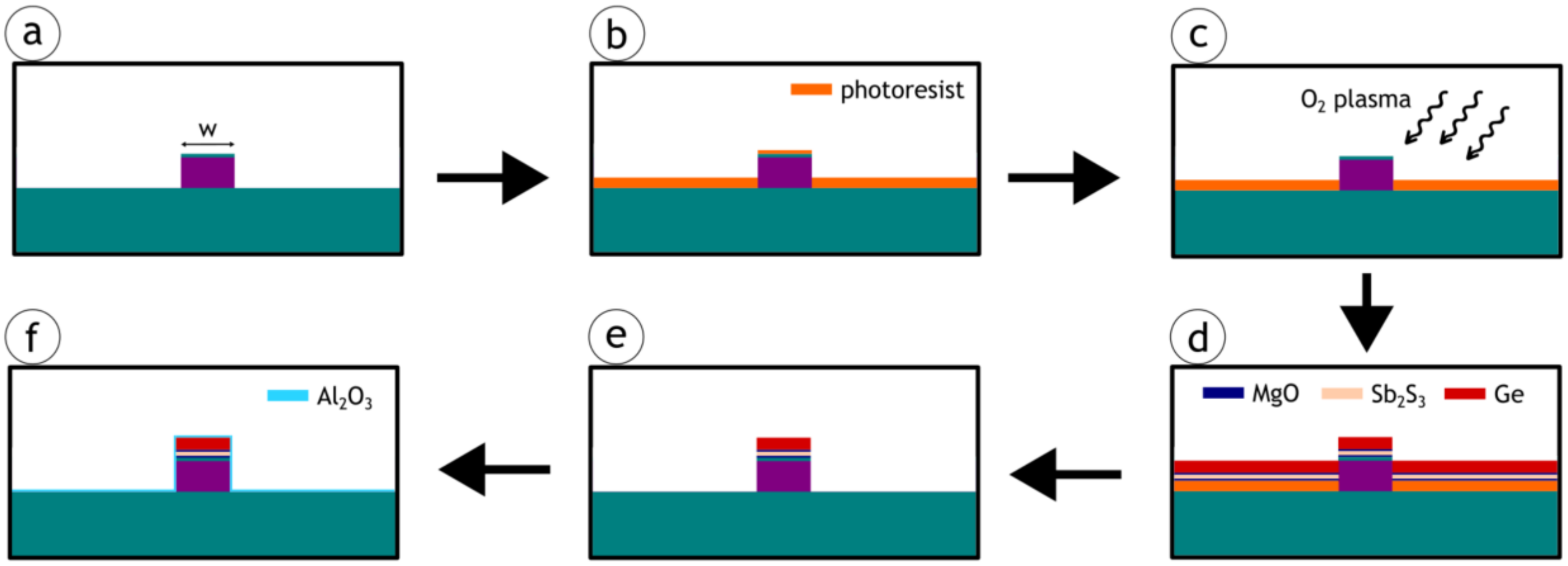

**Figure 9.** Fabrication steps including: **a**) SiGe-on-Si waveguide formation by RIE, **b**) photoresist spin-coating, **c**) removing the photoresist from the area between waveguides by $O_2$ plasma RIE, **d**) MgO, $Sb_2S_3$ and Ge deposition by EBPVD, **e**) lift-off, **f**) $Al_2O_3$ deposition for the purpose of Ge layer passivation.

Our device is based on a $Si_{0.6}Ge_{0.4}$-on-Si photonic waveguide described in Ref.[30]. Post fabrication processing of the chip took place in the *Nanolyon* cleanroom facility in Centrale Lyon. The process flow is shown schematically in Figure 9. A multilayer stack made of 6 nm of MgO, 50 nm of $Sb_2S_3$, 6 nm of MgO, and 280 nm of Ge was deposited using electron-beam physical vapor deposition (EBPVD) followed by a lift-off. To ensure selective deposition only atop the waveguides, an AZ5214 photoresist was spin-coated on the chip. Due to its thickness (~1 μm) which was smaller than the waveguide’s height (3.3 μm), we used self-aligned RIE with an $O_2$ flow of 40 sccm and a Radio-Frequency power of 40 W to remove the photoresist from the top of the waveguide while maintaining protection in the surrounding area. Finally, the sample was encapsulated with a 5 nm thick $Al_2O_3$ layer grown by atomic layer deposition (ALD) to reduce the optical absorption of the Ge film. The process was performed at a temperature of 200°C which ensured that the $Sb_2S_3$ remained in the amorphous state.

## Acknowledgments

This project has received funding from the European Union’s Horizon 2020 research and innovation programme under the Marie Skłodowska-Curie grant agreement Nº 101034328 and Nº 801512. We acknowledge the support of the International Associated Laboratory in Photonics between France and Australia (LIA ALPhFA), the Agence Nationale de la Recherche (MIRthFUL, ANR-21-CE24-0005 and PEPR OFCOC, ANR-22-PEEL-0005) and the Australian Research Council Centre of Excellence in Optical Microcombs for Breakthrough Science (COE COMBS, CE230100006).